# Microwave-Induced Formation of Gold Nanoparticles on CVD-Grown Graphene for Flexible Transparent Electrodes

Jisun Kim[1], Yoosuk Kim[2], Su-Il Lee[1], and Chong-Yun Park[1*]

[1] Department of Physics, Sungkyunkwan University, Suwon 16419, Republic of Korea

[2] Department of Physics, Saint Louis University, St. Louis, Missouri 63103, United States

*Corresponding author: cypark@skku.edu

## Abstract

Graphene grown by chemical vapor deposition (CVD) combines high optical transmittance with mechanical flexibility, but its relatively high sheet resistance after transfer limits its use in flexible transparent electrodes. In our previous work, we formed gold nanoparticles (Au-NPs) on graphene by dipping the films in an AuCl3 solution and then irradiating them with a MeV electron beam, without a separate annealing step for nanoparticle formation. Here, we used brief microwave irradiation to form Au-NPs on $AuCl_3$-treated graphene without an electron accelerator and examined how irradiation time affected electrode performance.

Scanning electron microscopy (SEM) revealed Au-NPs on graphene after 30 s of microwave irradiation. $AuCl_3$ treatment alone reduced the monolayer sheet resistance from approximately 430 to 280 $\Omega$ $sq^{-1}$. Irradiation for 30 s lowered it further to approximately 170 $\Omega$ $sq^{-1}$, the lowest value among the exposure times tested, at an optical transmittance of approximately 95.5 % at 550 nm. At 60 and 90 s, the Raman D band strengthened relative to the G band. The mean sheet resistance returned to approximately the value of the unirradiated $AuCl_3$-treated film at 60 s and exceeded that of pristine graphene at 90 s, consistent with increased defect scattering. Au-NP-decorated trilayer graphene on polyethylene terephthalate exhibited a sheet resistance of approximately 85 $\Omega$ $sq^{-1}$ at approximately 90 % transmittance. Near the end of 200 bending cycles, resistance had increased by approximately 12 % when bent to a radius of 5 mm and by 6 % when flat.

# Introduction

Graphene is a promising material for flexible transparent electrodes (TEs) owing to its high electrical conductivity and optical transmittance [1–6]. In addition, chemical vapor deposition (CVD) of hydrocarbon gases on metal surfaces enables the growth of large-area graphene films that can be transferred onto a range of substrates [7]. CVD-grown graphene TEs have also been examined in practical devices such as organic solar cells, although challenges remain for their implementation [8]. These developments raise the possibility of replacing indium tin oxide (ITO) with graphene as a TE material, particularly in flexible and large-area devices. ITO remains the standard transparent conductor in devices such as solar cells, touch panels, and organic light-emitting diode (OLED) displays. However, indium is regarded as a critical raw material, which has motivated efforts to find alternatives to ITO [9]. Moreover, ITO is mechanically brittle, and the cracks that form when it is bent make it poorly suited to flexible displays and touch screens. Materials, fabrication methods, and design strategies for flexible transparent electrodes have been reviewed extensively [10]. In particular, silver nanowires have been examined as transparent electrodes for ITO-free flexible solar cells and compared with other candidates such as graphene and carbon nanotubes (CNTs) [11].

For graphene-based TEs, much research has aimed to raise the electrical conductivity while keeping the optical transmittance nearly unchanged [7, 12–14]. Chemical doping, for instance, can substantially reduce the sheet resistance of CVD graphene [15], and decoration with gold nanoparticles (Au-NPs) has proven effective in lowering the sheet resistance of CVD graphene films [13, 14]. The resulting doping level, however, depends on how densely and uniformly the Au-NPs cover the graphene, and both coverage and uniformity are difficult to control because graphene is chemically inert. For example, the Au-NPs in Ref. [13] nucleated mostly along graphene wrinkles, and the doping effect diminished over time. In our previous work [16], we formed high-density, uniformly sized Au-NPs on large-area CVD graphene by MeV electron-beam irradiation of $AuCl_3$-coated graphene at room temperature under ambient conditions; Au-NP-decorated trilayer graphene prepared in this way exhibited a sheet resistance of 45 $\Omega$ $sq^{-1}$ at an optical transmittance of 90.2 %. The reactive surface groups of graphene oxide provide another route to nanoparticle deposition [17–19]. A simple method for decorating large-area CVD graphene with high-density

Au-NPs therefore remains desirable. Microwave irradiation has already been applied to decorate CNTs, CNT yarns, and graphene with metal nanoparticles (NPs) [20]. Microwave heating has applications in environmental engineering [21] and in the synthesis of metal nanoparticles, including Au nanoparticles [22, 23]. Lin et al. attributed nanoparticle formation within seconds on carbon substrates to local Joule heating [20].

The electron-beam approach of Ref. [16], however, depends on access to an electron-accelerator facility. The reported beam energies ranged from 1.0 to 2.0 MeV, and the 1.5 MeV protocol used a fluence of $1 \times 10^{16}$ $cm^{-2}$ (1760 s at 1 mA). In this study, we examined whether Au-NPs can instead be formed on large-area CVD graphene using a simple microwave setup with irradiation times of only tens of seconds. The film irradiated for 30 s lower sheet resistance than either pristine graphene or the unirradiated precursor-coated film. Longer exposures (60 and 90 s) increased both the relative intensity of the defect-related Raman D band and the sheet resistance, suggesting that defects formed during irradiation may offset the doping benefit.

## Experimental

Graphene was grown on Cu foil by thermal CVD following the procedure described in our previous work [16]. Briefly, Cu foil (25 μm thick, 99.8 % purity, Alfa Aesar) was annealed at 1050 °C for 2 h in 100 sccm $H_2$, and growth was then carried out at the same temperature for 30 min with 10 sccm $CH_4$ added to the $H_2$ flow (100 sccm). Cooling to room temperature was performed in Ar after the $CH_4$ supply had been shut off.

The graphene was transferred by wet-transfer method assisted by poly(methyl methacrylate) (PMMA) [24], as in Ref. [16], onto the substrate suited to each measurement: $SiO_2$ (300 nm)/Si(100) for Raman spectroscopy and scanning electron microscopy (SEM), and polyethylene terephthalate (PET) for sheet-resistance, transmittance, and bending measurements. In brief, PMMA was spin-coated on graphene/Cu at 1000 rpm for 10 s and cured at 80 °C for 3 min. After the Cu foil was dissolved in a Cu etchant (CE-100, Transene Company, Inc.), the PMMA/graphene film was lifted onto the target substrate. Finally, the PMMA was removed with acetone, followed by repeated rinsing with deionized water. Bilayer and trilayer films were prepared by repeating this transfer, placing each additional graphene monolayer onto the previously transferred film. All monolayers were grown on Cu foil under the same conditions.

After transfer onto SiO2/Si or PET, the graphene was treated with AuCl3 before microwave irradiation. A 10 mM $AuCl_3$ solution was prepared by dissolving $AuCl_3$ in 100 mL of 1,2-dichloroethane (DCE) with ultrasonication for 60 min. The transferred graphene was immersed in this solution for 5 s and then heated at 100 °C for 10 min to evaporate the DCE. Au-NPs were subsequently formed by irradiating the samples in a microwave reactor at a pressure of 10 mTorr and an output power of 1000 W at 2.45 GHz. The sample temperature during irradiation was not measured.

SEM (JEOL JSM-6700F) and transmission electron microscopy (TEM, JEOL JEM-2100F) were used to examine the morphology and structure of the Au-NP-decorated graphene. Raman spectra for evaluating the structure and doping of graphene were acquired with a Renishaw RM1000-inVia spectrometer under 514 nm excitation, and Raman maps were obtained with a confocal Raman spectrometer (WITec CRM200) under 532 nm excitation. Transmittance spectra were recorded with a UV-Vis-NIR spectrophotometer (Varian Cary 5000), and transmittance at 550 nm was used for comparison. The sheet resistance was measured by the four-point probe method with a commercial portable sheet-resistance meter. Bending tests were carried out with a home-built apparatus. Films on PET were bent to a radius of 5 mm over 200 cycles, with resistance measured alternately in the flat and bent states.

# Results and Discussion

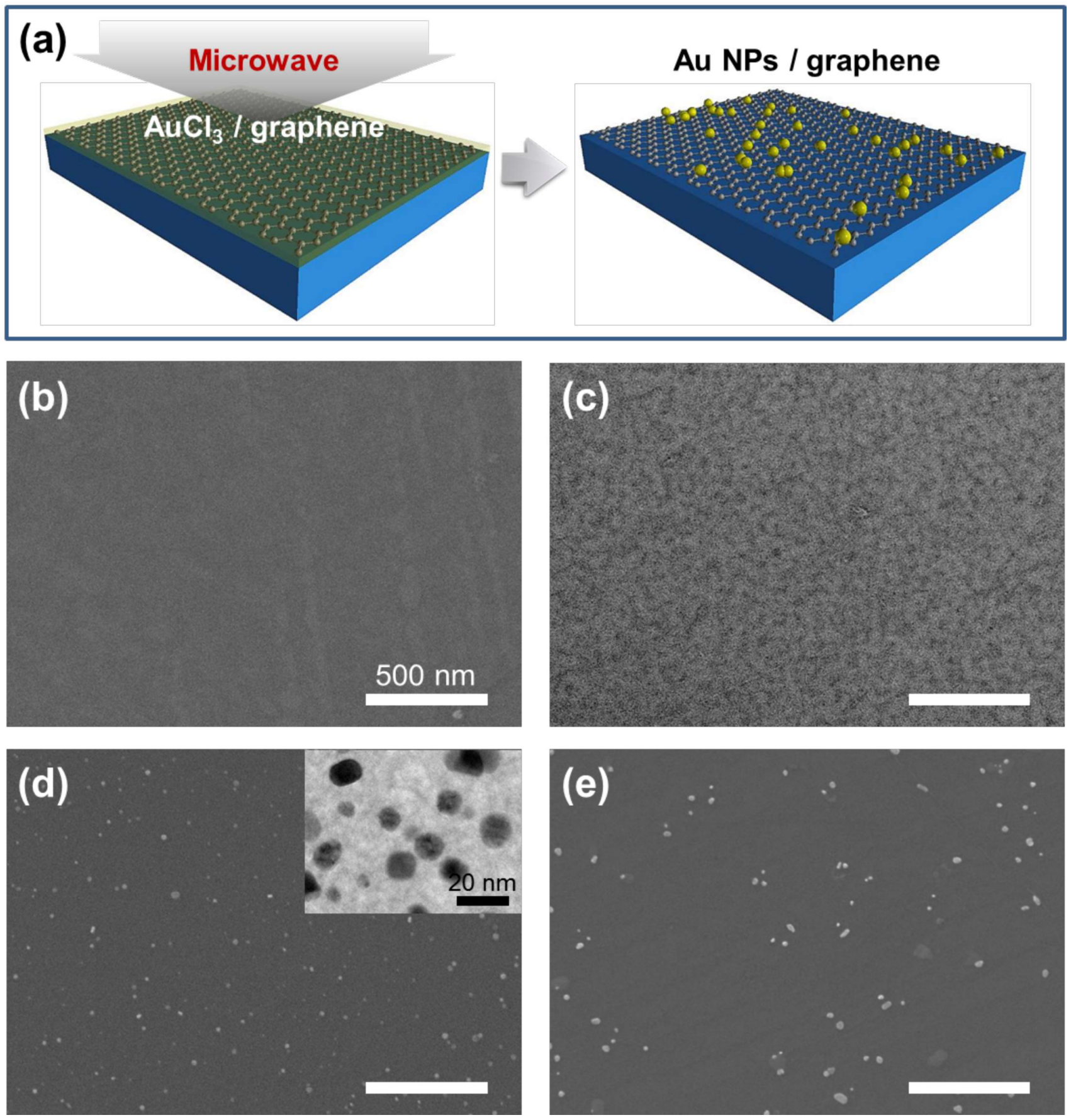

**Figure 1. (a)** Schematic illustration of the microwave-promoted formation of Au-NPs on $AuCl_3$-treated graphene. SEM images of **(b)** pristine graphene, **(c)** $AuCl_3$-coated graphene before microwave irradiation, and AuCl3-coated graphene irradiated for **(d)** 30 s and **(e)** 90 s. The inset in **(d)** shows a TEM image of several Au-NPs.

**Figure 1(a)** schematically illustrates the microwave-promoted formation of Au-NPs on $AuCl_3$-treated graphene. An SEM image of pristine graphene on $SiO_2$/Si is shown in **Fig. 1(b)**. Most of the pristine film was monolayer graphene, and bilayer and trilayer regions occupied only a small fraction. The layer composition is relevant because the morphology of Au on graphene has been reported to depend on the number of graphene layers [25]. **Figure 2(a)** shows Raman intensity maps of the G band (left) and D band (right) of monolayer graphene (top row) and stacked graphene (bottom row); the D-band intensity is low over the mapped areas, which appear nearly dark on the 0 - 300 color scale. No Au-NPs are visible on the $AuCl_3$-coated graphene before microwave irradiation (**Fig. 1(c)**), whereas distinct Au-NPs appear on the graphene films after irradiation for 30 and 90 s (**Figs. 1(d)** and **1(e)**). In these images, the Au-NPs formed after 90 s appear less uniform in size than those formed after 30 s. The TEM inset in **Fig. 1(d)** shows individual nanoparticles. The previously reported lattice parameter of 4.11 Å was measured on electron-beam-treated material [16].

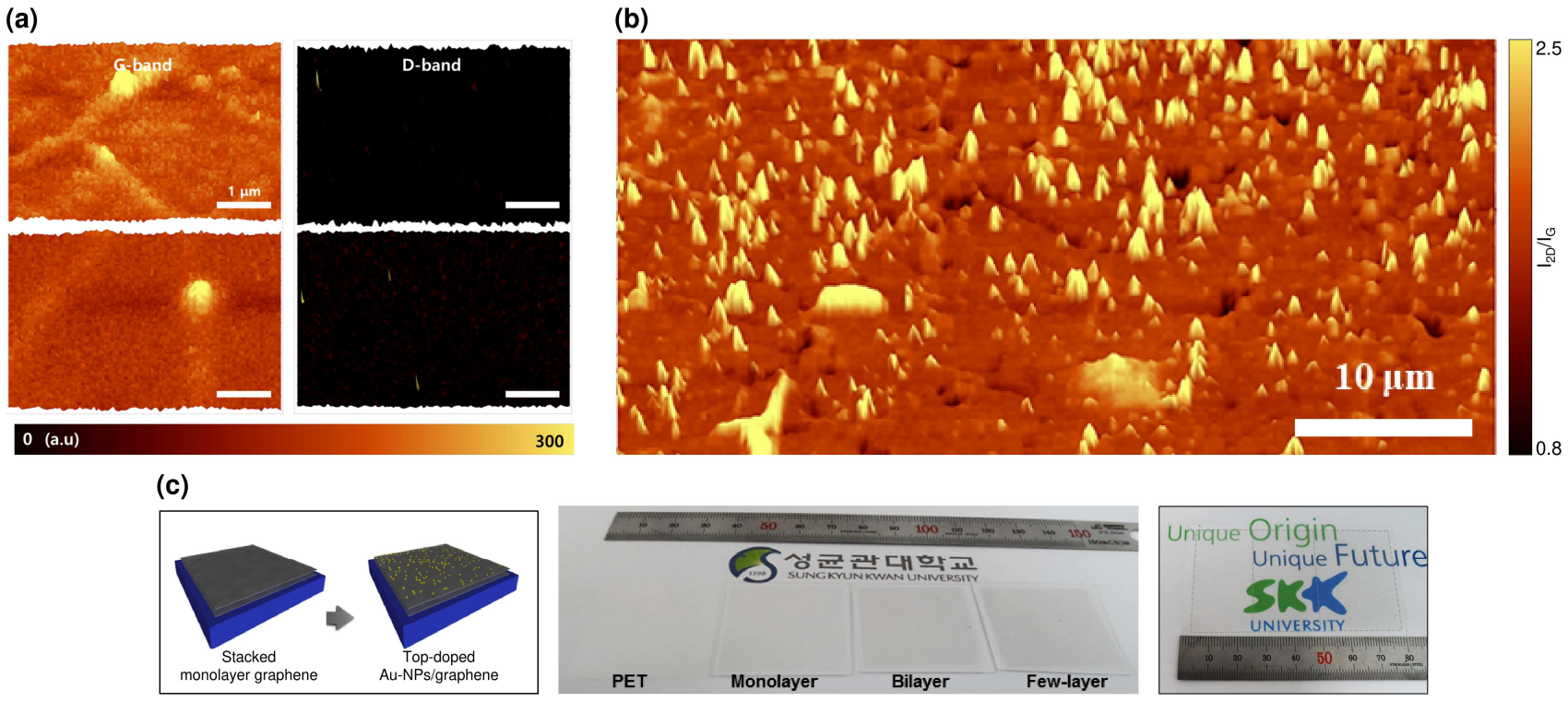

**Figure 2.** **(a)** Raman intensity maps of the G band (left) and D band (right) of monolayer graphene (top row) and stacked graphene (bottom row). **(b)** Raman map of the intensity ratio $I_{2D}/I_G$ of Au-NP-decorated graphene after microwave irradiation. **(c)** Schematic illustration of stacked monolayer graphene with Au-NPs on the top layer (left), photograph of bare PET and of monolayer, bilayer, and few-layer graphene films (middle), and photograph of a large-area stacked graphene film with three regions indicated by dashed lines (right).

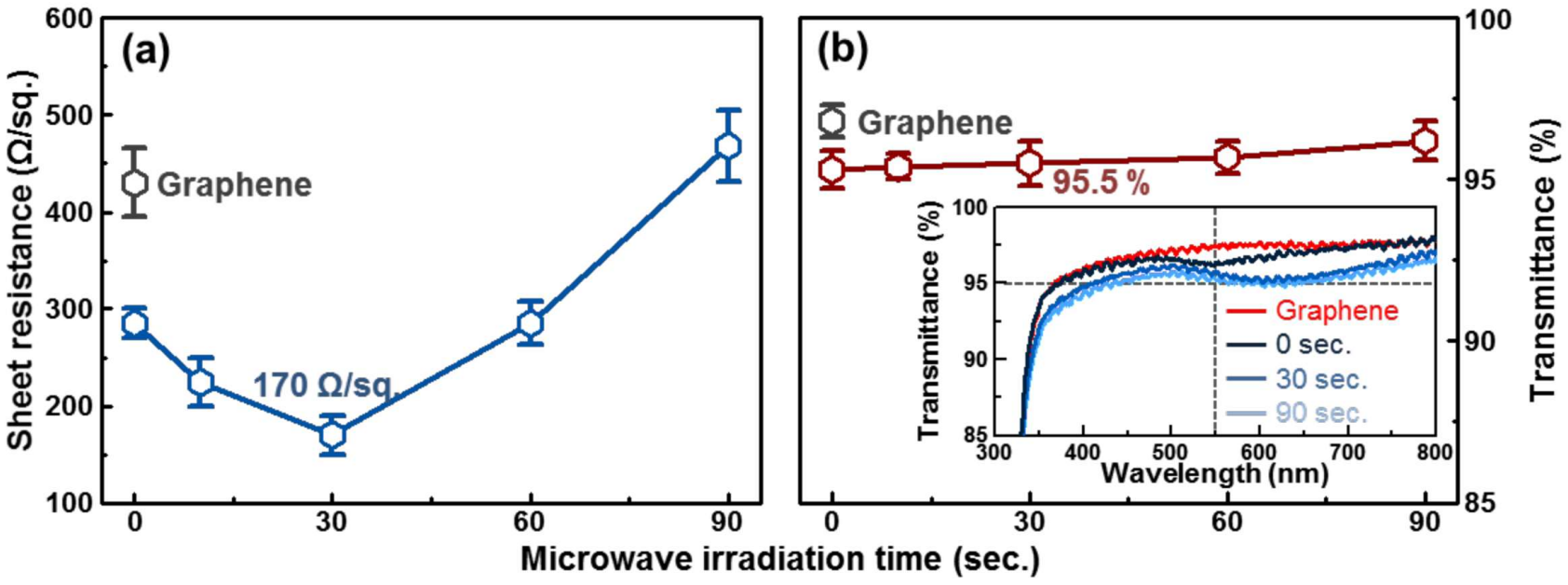

**Figure 3.** **(a)** Sheet resistance and **(b)** optical transmittance at 550 nm as functions of microwave irradiation time for graphene films treated with AuCl3 after transfer onto PET; the values for pristine graphene are shown for comparison. The inset in **(b)** shows the transmittance spectra of pristine graphene and of $AuCl_3$-coated films before irradiation (0 s) and after irradiation for 30 and 90 s. Error bars represent the standard deviation of repeated measurements.

The TE properties were evaluated using films prepared on PET substrates. The sheet resistance and the transmittance at 550 nm are plotted against microwave irradiation time in **Figs. 3(a)** and **3(b)**, respectively. $AuCl_3$ treatment without irradiation (0 s) reduced the sheet resistance from approximately 430 $\Omega$ $sq^{-1}$ for pristine graphene to approximately 280 $\Omega$ $sq^{-1}$. Treatment with $AuCl_3$ alone lowered the transmittance from approximately 97 % to approximately 95.3 %, a decrease of about 1.7 percentage points, and the main plot shows a subsequent change of less than one percentage point. Microwave irradiation for 30 s further reduced the sheet resistance to approximately 170 $\Omega$ $sq^{-1}$, while the transmittance remained at approximately 95.5 %. The inset of **Fig. 3(b)** shows the transmittance spectra of the graphene films on PET. Au-NPs could bridge weakly connected regions of the film, although their contribution to transport was not measured independently. At 60 s, the mean sheet resistance returned to approximately the 0 s value. At 90 s, the mean exceeded that of pristine graphene. To investigate this nonmonotonic behavior, Raman spectroscopy was performed (**Fig. 4**).

Resonant Raman spectroscopy was used to examine how microwave irradiation changed the structural and electronic properties of graphene. **Figure 4(a)** compares the spectra (1200 - 3000 $cm^{-1}$) of pristine graphene and of $AuCl_3$-coated graphene before irradiation (0 s) and after irradiation for 10, 30, 60, and 90 s. The characteristic D, G, and 2D bands of graphene are observed [26]. The G-band region (1550 - 1630 $cm^{-1}$) is enlarged in **Fig. 4(b)**, and **Fig. 4(c)** plots the G-band position and the G-to-D intensity ratio ($I_G/I_D$) against irradiation time. Relative to pristine graphene, the largest upshift of the G band was observed for the $AuCl_3$-treated sample before irradiation (0 s); with increasing irradiation time, the G-band position decreased, and after 90 s it was close to that of pristine graphene. The downshift is consistent with weaker charge doping, although strain can also shift the G band [26]. Electron transfer from graphene to Au is plausible given the reported work functions of monolayer graphene at charge neutrality (4.57 ± 0.05 eV [27]) and polycrystalline Au (approximately 5.1 eV [28]). Au-NP growth during prolonged irradiation is one possible explanation for a change in charge transfer. Moreover, $I_G/I_D$ remained nearly unchanged up to 30 s but decreased markedly at 60 and 90 s. This decrease is consistent with increased defect-related scattering in graphene [29]. A Raman map of $I_{2D}/I_G$ for Au-NP-decorated graphene after microwave irradiation is shown in **Fig. 2(b)**.

**Figures 4(d)–4(f)** show a proposed interpretation of the transport and Raman trends. At 30 s, SEM showed Au-NPs, and the monolayer sheet resistance reached its lowest measured value. However, at longer exposures, additional defect scattering may increase the resistance. This interpretation is consistent with the marked decrease in $I_G/I_D$ at 60 and 90 s and the pronounced D band at 90 s (**Figs. 4(a)** and **4(c)**).

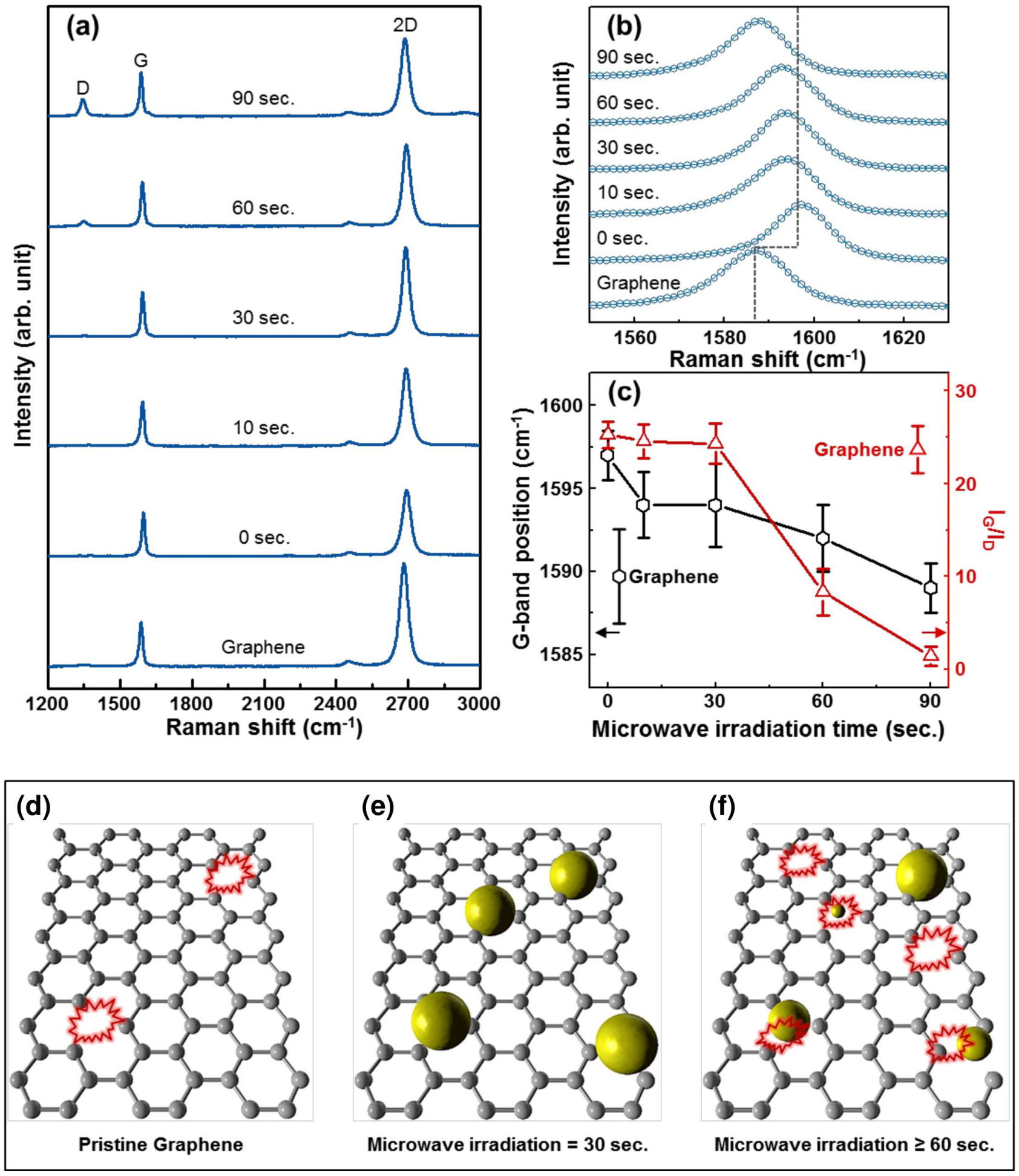

**Figure 4.** **(a)** Raman spectra of pristine graphene and of $AuCl_3$-coated graphene before irradiation (0 s) and after microwave irradiation for 10, 30, 60, and 90 s. **(b)** G-band region of the Raman spectra. **(c)** G-band position and $I_G/I_D$ as functions of microwave irradiation time; the separately labeled pristine-graphene symbols are reference values with no associated exposure time. Schematics show **(d)** pristine graphene and Au-NP-decorated graphene after **(e)** 30 s and **(f)** 60 s or longer.

Multilayer graphene has been combined with interlayer doping or metal-nanowire networks to lower the sheet resistance of transparent conductors [30, 31]. To lower the sheet resistance further, bilayer and trilayer Au-NP-decorated films were prepared by stacking monolayer graphene through repeated transfer followed by AuCl3 treatment of the exposed top surface and microwave irradiation of the stack. The schematic on the left of **Fig. 2(c)** depicts stacked monolayer graphene in which only the top layer is decorated with Au-NPs. Photographs of the films with different numbers of layers are shown in the middle and on the right of **Fig. 2(c)**. Hereafter, Au-NP-decorated monolayer, bilayer, and trilayer graphene are denoted A1L-G, A2L-G, and A3L-G, respectively. **Figure 5(a)** summarizes the sheet resistance and transmittance at 550 nm of these films versus the number of stacked layers. Adding layers lowered both the sheet resistance and transmittance. A3L-G exhibited a sheet resistance of approximately 85 $\Omega$ $sq^{-1}$ at an optical transmittance of approximately 90 %. **Figure 5(b)** plots the sheet resistance versus transmittance for Au-NP-decorated graphene on PET with different numbers of stacked layers. According to the Beer–Lambert law, the transmittance $T$ of light through a homogeneous material is $T = exp(-\alpha d)$, where $\alpha = 4\pi k/\lambda$ is the effective absorption coefficient, $d$ is the film thickness, $k$ is the extinction coefficient, and $\lambda$ is the wavelength of the incident light. The sheet resistance is given by $R_s = 1/(Gd)$, where $G$ is the electrical conductivity of the material. Combining these two equations yields

$$R_{\mathrm{s}} = \frac{-4\pi k}{G\lambda} \tag{1}$$

For the reference curve in **Fig. 5(b)**, we used an extinction coefficient of $k = 1.3$ [32] and a basal-plane conductivity of $G = 2.1 \times 10^6$ S $m^{-1}$ for highly oriented pyrolytic graphite [32, 33].

The sheet resistance calculated from **Eq. (1)** is plotted as a function of transmittance in **Fig. 5(b)** (solid line) for comparison with the experimental results. Whereas pristine graphene lies close to the calculated curve, the Au-NP-decorated films lie below it, indicating lower sheet resistance at a given transmittance than the graphite model predicts. **Figure 5(c)** maps the sheet resistance over an Au-NP-decorated stacked graphene film on PET (photograph in **Fig. 2(c)**, right) containing A1L-G, A2L-G, and A3L-G regions; within each region, the sheet resistance is relatively uniform.

To compare our films with other transparent electrodes, we used the ratio of the dc conductivity to the optical conductivity, $\sigma_{dc}/\sigma_{op}$, as a figure of merit [34]. For thin conducting films, the transmittance and sheet resistance are related by [34]

$$\frac{\sigma_{\mathrm{dc}}}{\sigma_{\mathrm{op}}} = \frac{Z_0}{2R_{\mathrm{s}}(T^{-1/2}-1)} \tag{2}$$

where $Z_0 \approx 377\ \Omega$ is the impedance of free space and $R_s$ is the sheet resistance. In **Eqs. (1)** and **(2)**, $T$ is the transmittance expressed as a fraction. A value of $\sigma_{dc}/\sigma_{op} \approx 35$ corresponds to $100\ \Omega\ sq^{-1}$ at 90 % transmittance [35]. **Table 1** lists the values estimated for our films together with those of selected graphene-based and silver-nanowire transparent electrodes [7, 13, 14, 16, 34].

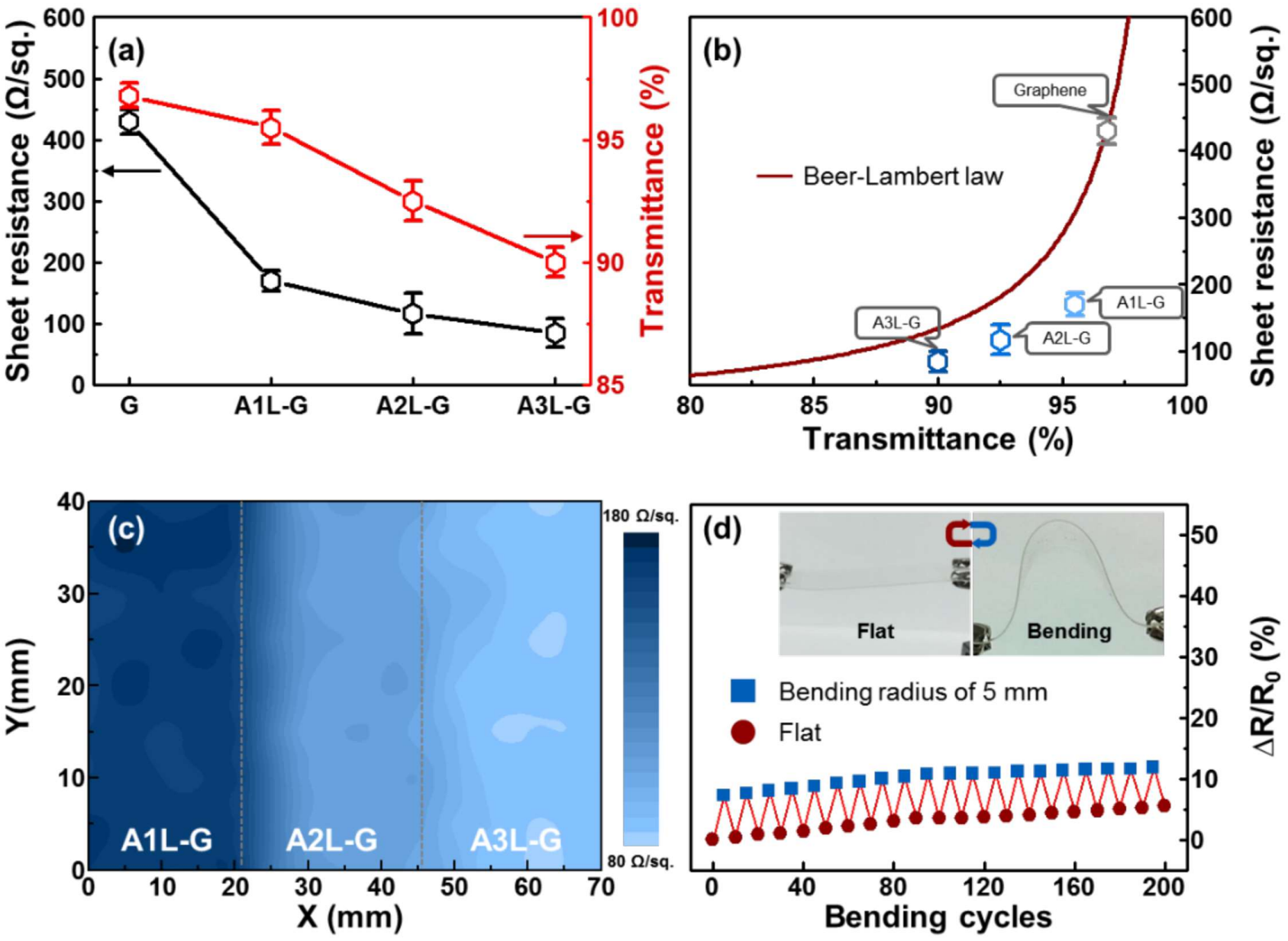

**Figure 5.** **(a)** Sheet resistance and optical transmittance at 550 nm of pristine graphene (G) and of Au-NP-decorated monolayer (A1L-G), bilayer (A2L-G), and trilayer (A3L-G) graphene for comparison across layer counts. **(b)** Sheet resistance versus transmittance at 550 nm; the solid line was calculated from **Eq. (1)** based on the Beer–Lambert law. **(c)** Spatial distribution of the sheet resistance of Au-NP-decorated stacked graphene on a PET film comprising A1L-G, A2L-G, and A3L-G regions. **(d)** Relative resistance change ($\Delta R/R_0$) of A3L-G on a PET film during 200 bending cycles, measured in the flat state and at a bending radius of 5 mm. The inset in **(d)** shows A3L-G in the flat and bent states. Error bars in **(a)** represent the standard deviation of repeated measurements.

In this work, sheet resistance and transmittance were estimated from the main panels of **Figs. 3** and **5(a)**. The figure of merit $\sigma_{dc}/\sigma_{op}$ was calculated from the displayed values using $Z_0$ = 377 Ω in **Eq. (2)** and rounded to the nearest integer. The $R_s$ and $T$ values of the literature entries are those reported in the abstracts of the cited papers. Because the processing methods, substrates, and numbers of layers differ among the samples, the comparison is intended for reference only.

**Table 1.** Sheet resistance, transmittance at 550 nm, and figure of merit $\sigma_{dc}/\sigma_{op}$ of the films in this work and of selected graphene-based and silver-nanowire transparent electrodes.

| Sample | $R_s$ (Ω $sq^{-1}$) | $T$ at 550 nm (%) | $\sigma_{dc}/\sigma_{op}$ | Ref. |
| --- | --- | --- | --- | --- |
| Pristine graphene | ≈430 | ≈97 | ≈29 | This work, Fig. 3 |
| $AuCl_3$-treated, 0 s | ≈280 | ≈95.3 | ≈28 | This work, Fig. 3 |
| $AuCl_3$-treated, 10 s | ≈225 | ≈95.3 | ≈34 | This work, Fig. 3 |
| $AuCl_3$-treated, 30 s (A1L-G) | ≈170 | ≈95.5 | ≈48 | This work, Fig. 3 |
| $AuCl_3$-treated, 60 s | ≈285 | ≈95.7 | ≈30 | This work, Fig. 3 |
| $AuCl_3$-treated, 90 s | ≈470 | ≈96.2 | ≈21 | This work, Fig. 3 |
| A2L-G | ≈115 | ≈92.5 | ≈41 | This work, Fig. 5(a) |
| A3L-G | ≈85 | ≈90 | ≈41 | This work, Fig. 5(a) |
| Au-NP/trilayer graphene, MeV electron beam | 45 | 90.2 | ≈79 | [16] |
| $AuCl_3$-doped CVD graphene on quartz | 150 | 87 | ≈17 | [13] |
| Layer-by-layer $AuCl_3$-doped four-layer graphene | 54 | 85 | ≈41 | [14] |
| Doped four-layer graphene, roll-to-roll | ≈30 | ≈90 | ≈116 | [7] |
| Silver nanowire network | 13 | 85 | ≈171 | [34] |

In the monolayer irradiation series, $\sigma_{dc}/\sigma_{op}$ is largest for the film irradiated for 30 s (≈48); it is higher than that of the $AuCl_3$-treated film before irradiation (0 s, ≈28) and decreases again at 60 and 90 s (≈30 and ≈21, respectively). The same 30 s film also had the lowest mean sheet resistance in this series. A3L-G (≈85 Ω $sq^{-1}$ at ≈90 %) has a figure of merit of ≈41, which is higher than the value of ≈35 corresponding to 100 Ω $sq^{-1}$ at 90 % transmittance [35]. The values obtained here are, however, lower than those of the Au-NP/trilayer graphene prepared by MeV electron-beam irradiation in our previous work (≈79 [16]) and of roll-to-roll doped four-layer graphene (≈116 [7]), and they remain well below that of the silver-nanowire network (≈171 [34]). The values for A2L-G and A3L-G (≈41) are comparable to that of layer-by-layer $AuCl_3$-doped four-layer graphene (≈41 [14]), and all values obtained here are higher than that of $AuCl_3$-doped CVD graphene (≈17 [13]). The microwave process formed Au-NPs within 30 s without an electron accelerator. The electron-beam protocol described in Ref. [16] used an exposure of 1760 s at 1 mA.

**Figure 5(d)** shows the resistance change of A3L-G over 200 bending cycles. Near the end of the test, resistance was approximately 12 % above the initial value when bent to a radius of 5 mm and 6 % above it when flat.

The decrease in sheet resistance after $AuCl_3$ treatment is consistent with p-type doping, although carrier polarity and density were not verified by Hall measurements, and the chemical state of Au was not examined by X-ray photoelectron spectroscopy. At 60 and 90 s, the Raman D band strengthened relative to the G band as sheet resistance increased. This trend suggests that defects contributed to carrier scattering, but their contribution to the resistance increase could not be quantified. Because the sample temperature during irradiation was not measured and no temperature-matched heating control was included, the extent to which heating accounted for the observed changes remains unclear. The reported error bars describe variation among repeated measurements. Long-term stability in air also remains to be assessed, particularly in light of the gradual loss of doping previously reported for Au-doped graphene [13].

## Conclusion

Building on our earlier electron-beam study [16], we formed Au-NPs on graphene by brief microwave irradiation. Irradiation for 30 s reduced the sheet resistance to approximately 170 $\Omega$ $sq^{-1}$ at an optical transmittance of approximately 95.5 %. In contrast, irradiation for 60 and 90 s decreased the Raman $I_G/I_D$ ratio. The mean sheet resistance returned to approximately the 0 s value at 60 s and exceeded the pristine value at 90 s, suggesting that irradiation-induced defects may offset the doping benefit. Au-NP-decorated trilayer graphene films exhibited a sheet resistance of approximately 85 $\Omega$ $sq^{-1}$ at an optical transmittance of approximately 90 %, with resistance increases of approximately 12 % when bent to a 5 mm radius and 6 % when flat near the end of 200 cycles. The figures of merit of our best films ($\sigma_{dc}/\sigma_{op} \approx 41$ - $48$) are lower than that of the Au-NP/trilayer graphene prepared by electron-beam irradiation ($\sigma_{dc}/\sigma_{op} \approx 79$) [16]. The microwave process requires no electron accelerator. This short irradiation step could be useful in fabricating graphene electrodes for flexible touch screens, electronic paper, and solar cells.